\documentclass[aps,prl,twocolumn,superscriptaddress,floatfix,reprint,preprintnumbers]{revtex4-2}

\usepackage{amsmath,amssymb,amsfonts}
\usepackage{graphicx}
\usepackage{hyperref}
\usepackage{xcolor}
\usepackage[normalem]{ulem}
\usepackage{tikz}
\usepackage{subcaption}
\usetikzlibrary{calc,arrows,arrows.meta,decorations.markings,
                shapes.misc,decorations.pathmorphing}
\usepackage{CJK}
\usepackage{makecell}
\usepackage{booktabs,tabularx}
\usepackage{comment}

\newcommand{\PT}{\mathrm{PT}}
\newcommand{\Disc}{\mathrm{Disc}}
\newcommand{\tr}{\mathrm{tr}}
\newcommand{\lp}{\mathrm{LP}}
\newcommand{\T}{\mathbf T}
\newcommand{\Sp}{\mathrm{Sp}}

\newcommand{\topic}[1]{\emph{#1.}\enspace}

\begin{document}
\preprint{MPP-2026-240}
\title{Full-Color Two-Loop Six-Gluon Amplitudes in $\mathcal{N}{=}4$ Super Yang-Mills Theory}

\begin{CJK*}{UTF8}{}
\CJKfamily{gbsn}
\author{Qu Cao (曹趣)}
\email{caoqu@westlake.edu.cn}
\affiliation{Department of Physics, School of Science, Westlake University, Hangzhou 310030, China}
\affiliation{Institute of Natural Sciences, Westlake Institute for Advanced Study, Hangzhou 310024, China}
\author{Qinglin Yang (杨清霖)}
\email{qlyang@mpp.mpg.de}
\affiliation{Max Planck Institut f\"ur Physik, Werner Heisenberg Institut, D-85748 Garching bei M\"unchen, Germany}
\author{Liang Zhang (张亮)}
\email{zhangliang@westlake.edu.cn}
\affiliation{Department of Physics, School of Science, Westlake University, Hangzhou 310030, China}
\affiliation{Institute of Natural Sciences, Westlake Institute for Advanced Study, Hangzhou 310024, China}

\begin{abstract}
We determine the symbols of the full-color two-loop six-gluon hard functions in $\mathcal{N}{=}4$ super Yang--Mills (sYM) theory in both the maximally helicity-violating (MHV) and next-to-MHV (NMHV) sectors. We construct a candidate alphabet of 4,519 letters by combining known lower-point and planar alphabets with a Landau analysis of nonplanar six-point topologies, and obtain the color-dressed prefactors from four-dimensional cuts. After imposing symmetries and spurious-pole cancellation, we fix the ansatz uniquely using timelike collinear factorization and only the color structure of spacelike splitting for the same gluon pair. The results reproduce the timelike triple-collinear limit and the leading multi-Regge logarithm in all color components. We also extract full-color symbols for two-loop spacelike triple-collinear splitting corrections and double-soft gluon currents.
\end{abstract}

\maketitle
\end{CJK*}

\section{Introduction}
Scattering amplitudes provide one of the key bridges between theoretical studies of quantum field theory (QFT) and experimental physics. Over the past decades, the study of scattering amplitudes in planar $\mathcal{N}{=}4$ sYM has brought many novel ideas, both for perturbative calculations and for understanding the mathematical structures of perturbative QFT (\cite{Arkani-Hamed:2008owk}, see also the review in \cite{Arkani-Hamed:2022rwr}). Owing to dual conformal invariance (DCI) \cite{Drummond:2008vq,Drummond:2009fd,Drummond:2007au}, the kinematic dependence up to five points is fully captured by the Bern--Dixon--Smirnov (BDS) ansatz \cite{Bern:2005iz}. Starting from six particles, non-trivial DCI functions are allowed, and remarkable advances have been made, including all-loop recursion relations and the Amplituhedron \cite{Arkani-Hamed:2010zjl,Arkani-Hamed:2013jha}, Grassmannian geometry and the classification of Yangian invariants \cite{Arkani-Hamed:2012zlh}, and the cluster/Steinmann bootstrap (see the review \cite{Caron-Huot:2020bkp} and the state-of-the-art results \cite{Claude:2026nine,He:2026nine,He:2025tyv,Dixon:2026sjg}) based on symbol calculus \cite{Duhr:2011zq,Goncharov:2010jf}, {\it etc.}

However, much less is known beyond the planar limit. The absence of planar DCI makes the calculations and structures of full-color $\mathcal{N}{=}4$ sYM amplitudes much more intricate, and their calculations mainly rely on integration-by-parts (IBP) reduction \cite{Laporta:2000dsw} and the canonical differential equation (CDE) method \cite{Henn:2013pwa}, as in phenomenologically relevant theories such as QCD. Four-point amplitudes have been calculated up to three loops \cite{Henn:2016jdu} and five-point amplitudes up to two loops \cite{Chicherin:2018yne,Abreu:2018aqd}, both based on special-function bases constructed using CDEs \cite{Henn:2020lye,Chicherin:2020oor}. Moving to six massless particles, complete CDEs and the corresponding special functions are currently known only in the planar limit \cite{Abreu:2024fei,Henn:2025xrc,Liu:2026hdp}. The increasing numbers of kinematic scales and integral topologies both pose significant challenges to a complete calculation of the Feynman integrals, as well as hexagonal amplitudes  \cite{Carrolo:2025agz,Carrolo:2026qpu}.

In this work, we instead adopt the symbol-bootstrap approach to determine the six-point amplitudes in $\mathcal{N}{=}4$ sYM theory with full color dependence, schematically given by \footnote{Following Ref.~\cite{Abreu:2018aqd}, we factor out $e^{-\gamma_E\epsilon}g^2 N_c/(4\pi)^{2-\epsilon}$ per loop in the perturbative expansion $\mathcal{A}_6=\sum_{L\ge 0}[e^{-\gamma_E\epsilon}g^2 N_c/(4\pi)^{2-\epsilon}]^L\mathcal{A}_6^{(L)}$ in $D=4-2\epsilon$ dimensions. The fundamental $SU(N_c)$ generators are normalized as $\operatorname{tr}[T^a T^b]=\delta^{ab}$, with shorthand $\operatorname{tr}[i_1\cdots i_m]\equiv\operatorname{tr}[T^{a_{i_1}}\cdots T^{a_{i_m}}]$. The sums run over inequivalent permutations of the external labels, modulo cyclic rotations within each trace and permutations of the traces, acting simultaneously on the partial amplitudes. We group each trace product with its simultaneous reversal, counting self-reversing products once. ST and SLST denote leading and subleading single traces, respectively, while DT and TT denote double and triple traces.}
\begin{align}
\mathcal A_6^{(2)}
={}& \sum{} \operatorname{tr}[123456]\left(
A^{\mathrm{ST}}[123456]
+\frac{A^{\mathrm{SLST}}[123456]}{N_c^2}
\right)
\notag\\
&+\sum{}
\frac{\operatorname{tr}[12]\operatorname{tr}[3456]}{N_c}\,
A^{\mathrm{DT}}[12|3456]
\notag\\
&+\sum{}
\frac{\operatorname{tr}[123]\operatorname{tr}[456]}{N_c}\,
A^{\mathrm{DT}}[123|456]
\notag\\
&+\sum{}
\frac{\operatorname{tr}[12]\operatorname{tr}[34]
      \operatorname{tr}[56]}{N_c^2}\,
A^{\mathrm{TT}}[12|34|56].
\label{eq:colour-decomposition}
\end{align}

We focus on the hard function
$H_6=\lim_{\epsilon\to0}Z_6^{-1}\mathcal{A}_6$,
obtained after subtracting the infrared divergences in the minimal-subtraction scheme
using the dipole formula~\cite{Catani:1998bh,Becher:2009qa},
\begin{equation}\label{eq:Hdef}
H_6^{(2)}{=}A_{6,0}^{(2)}{+}6 A_{6,2}^{(1)}{+}\frac{2}{N_c}\sum_{1\le i<j\le 6}\mathbf{T}_i\cdot\mathbf{T}_j\log\left(\frac{{-}s_{ij}{-}i0}{\mu^2}\right) A_{6,1}^{(1)}, 
\end{equation}
where we denote $\mathcal{A}_6^{(L)}=\sum_{m}\epsilon^mA_{6,m}^{(L)}$  with $\epsilon=(4{-}D)/2$ the dimensional-regularization parameter and $\mu$ the renormalization scale. Here  $s_I=(\sum_{i\in I}p_i)^2$ are Mandelstam invariants of the massless external momenta $p_i$  with causal prescription $-i0$, and $\mathbf{T}_i$ denotes the adjoint color-charge operator of particle $i$, $(\mathbf{T}_i^a)_{bc}=-if^{abc}$, normalized so that $\mathbf{T}_i^2=N_c$ and $\sum_{i=1}^6\mathbf{T}_i=0$.

We conjecture that such a subtraction cancels the evanescent contributions introduced by dimensional regularization of the integrand~\cite{Bern:2008ap,Kosower:2010yk}, and since all two-loop six-point integrands in $\mathcal{N}{=}4$ sYM admit pure $\mathrm{d}\log$ representations free of elliptic cuts \cite{Bourjaily:2019iqr,Bourjaily:2021iyq}, the symbol of the hard function can be organized as
\begin{equation}
 \mathcal{S}[H_6^{(2,k)}]=\sum_{\alpha=1}^{N_k} P^{(k)}_\alpha\,S_\alpha^{(4,k)}\,.
 \label{eq:ansatz}
\end{equation}
Here, $\mathcal{S}[\cdot]$ denotes the symbol map, $P^{(k)}_\alpha$ are four-dimensional kinematic prefactors dressed with color factors, obtained using leading singularities \cite{Cachazo:2008vp} and the on-shell-diagram method developed in $\mathcal{N}{=}4$ sYM theory. The second superscript $k$ labels the N$^k$MHV sector. There are $N_0=415$ linearly independent kinematic prefactors for MHV amplitudes and $N_1=2250$ for NMHV amplitudes. The $S_\alpha^{(4,k)}$, which are the targets of our calculation, are weight-four symbols in both cases.

We begin by constructing a candidate six-point non-planar symbol alphabet from the union of known letters, {\it i.e.}, those from the planar six-point alphabet \cite{Henn:2025xrc,Liu:2026hdp} and the non-planar five-point one-mass alphabet \cite{Abreu:2023rco}, supplemented by a Landau analysis \cite{Landau:1959fi} of genuinely six-point non-planar integrals. In total, this construction yields 4,519 candidate symbol letters. We then perform a symbol bootstrap for all $S_\alpha^{(4,k)}$. After imposing basic symmetry constraints and requiring the cancellation of spurious poles in the ansatz, we find that two special collinear limits, namely the timelike collinear limit of the full hard function and the color structure of the spacelike collinear limit \cite{Catani:2011st,Henn:2024qjq} of one of its discontinuities, are sufficient to fix the ansatz and obtain a unique result.

We perform non-trivial consistency checks, including the triple-collinear limits \cite{Catani:1998nv}, soft limits \cite{Dixon:2019lnw}, and multi-Regge limits \cite{Fadin:2006bj,Lipatov:2010qg,Lipatov:2012gk}. We also extract useful additional results, such as spacelike triple-collinear splitting corrections and double-soft currents \cite{Catani:1999ss,Czakon:2022dwk,Zhu:2020ftr}, by taking various limits of our bootstrapped results at the symbol level.

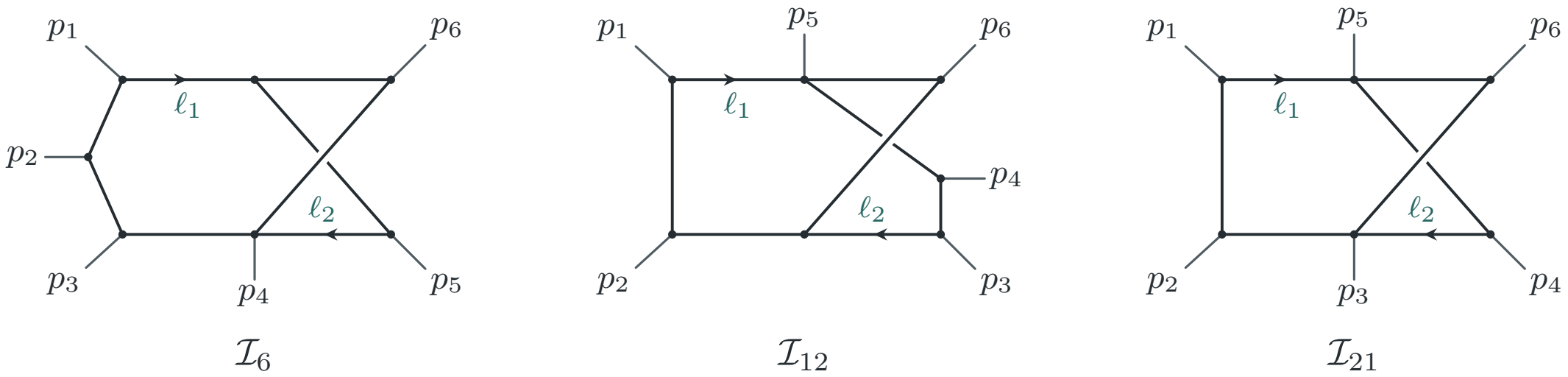
\begin{figure*}[t]
\centering
\definecolor{graphink}{HTML}{252D32}
\definecolor{kinematic}{HTML}{266763}
\definecolor{outerleg}{HTML}{505C62}
\resizebox{.80\textwidth}{!}{%
\begin{tikzpicture}[
  x=1cm,y=1cm,line cap=round,line join=round,
  propagator/.style={draw=graphink,line width=.76pt},
  external leg/.style={draw=outerleg,line width=.61pt},
  loop flow/.style={propagator,postaction={decorate},decoration={markings,
    mark=at position .49 with {\arrow{Stealth[length=3.5pt,width=3.2pt]}}}},
  loop label/.style={font=\footnotesize,text=kinematic,inner sep=0pt},
  momentum/.style={font=\small,text=graphink,inner sep=1.1pt}]
  \foreach \offset/\diagram/\lowerleg in {0/6/3,5.12/12/2,10.24/21/2}{
    \begin{scope}[xshift=\offset cm]
      \coordinate (A) at (-1.23,.72);
      \coordinate (B) at (-1.55,0);
      \coordinate (C) at (-1.23,-.72);
      \coordinate (L) at (0,.72);
      \coordinate (R) at (0,-.72);
      \coordinate (M) at (1.27,.72);
      \coordinate (E) at (1.27,-.72);
      \coordinate (F) at (1.27,-.20);
      \draw[loop flow] (A)--(L) node[loop label,midway,below=3pt] {$\ell_1$};
      \draw[propagator] (C)--(R) (L)--(M);
      \draw[loop flow] (E)--(R) node[loop label,midway,above=3pt] {$\ell_2$};
      \draw[external leg] (A)--++(-.34,.31) node[momentum,anchor=south east] {$p_1$};
      \draw[external leg] (C)--++(-.34,-.31) node[momentum,anchor=north east] {$p_{\lowerleg}$};
      \draw[external leg] (M)--++(.32,.32) node[momentum,anchor=south west] {$p_6$};
      \ifnum\diagram=6\relax
        \draw[propagator] (A)--(B)--(C);
        \draw[external leg] (B)--++(-.40,0) node[momentum,anchor=east] {$p_2$};
        \fill[graphink] (B) circle[radius=1.10pt];
      \else
        \draw[propagator] (A)--(C);
        \draw[external leg] (L)--++(0,.42) node[momentum,anchor=south] {$p_5$};
      \fi
      \ifnum\diagram=12\relax
        \draw[propagator] (L)--(F)--(E);
        \draw[external leg] (F)--++(.41,0) node[momentum,anchor=west] {$p_4$};
        \draw[external leg] (E)--++(.32,-.32) node[momentum,anchor=north west] {$p_3$};
        \fill[graphink] (F) circle[radius=1.10pt];
      \else
        \draw[propagator] (L)--(E);
        \draw[external leg] (R)--++(0,-.42) node[momentum,anchor=north]
          {$p_{\ifnum\diagram=6\relax 4\else 3\fi}$};
        \draw[external leg] (E)--++(.32,-.32) node[momentum,anchor=north west]
          {$p_{\ifnum\diagram=6\relax 5\else 4\fi}$};
      \fi
      \draw[white,line width=3.6pt] ($(M)!.28!(R)$)--($(M)!.65!(R)$);
      \draw[propagator] (M)--(R);
      \foreach \vertex in {A,C,L,R,M,E}
        \fill[graphink] (\vertex) circle[radius=1.10pt];
      \node[font=\normalsize,inner sep=0pt,text=graphink] at (0,-1.84)
        {$\mathcal{I}_{\diagram}$};
    \end{scope}
  }
  \path ([xshift=-4pt,yshift=-4pt]current bounding box.south west)
    rectangle ([xshift=4pt,yshift=4pt]current bounding box.north east);
\end{tikzpicture}%
}
\caption{\label{fig:landau-graphs}Nonplanar two-loop graphs yielding genuine six-point nonplanar letters. The arrows indicate the loop momenta $\ell_1$ and $\ell_2$.}
\end{figure*}

\begin{table}[tb]
\caption{\label{tab:alphabet}Origins of the candidate letters and number used in each symbol. }
\centering\small
\begin{tabular*}{\columnwidth}{@{\extracolsep{\fill}}lrrr@{}}
\toprule
Origin & Candidates & MHV & NMHV\\
\midrule
Planar hexagon & 1,639 & 904 & 1,024\\
One-mass pentagon & 1,350 & 360 & 1,260\\
$\mathcal{I}_6$ and $\mathcal{I}_{12}$ & 810 & 0 & 0\\
$\mathcal{I}_{21}$, even & 180 & 180 & 180\\
$\mathcal{I}_{21}$, parity-odd & 180 & 180 & 180\\
$\mathcal{I}_{21}$, Galois-odd & 360 & 360 & 360\\
\midrule
Total & 4,519 & 1,984 & 3,004\\
\bottomrule
\end{tabular*}
\end{table}

\section{Preparing the ansatz} 

\topic{\underline{1.The alphabet}}\quad To prepare the alphabet, we first collect the letters from known integrals, counting letters modulo multiplicative relations and constant factors. The planar two-loop six-point integrals involve 167 letters through weight four at a fixed ordering~\cite{Henn:2025xrc,Liu:2026hdp}. Permuting the external momenta gives 1,639 independent letters. Five-point integrals with one massive external leg provide a second source. Identifying the massive momentum with the sum of two massless six-point momenta embeds their 204 letters~\cite{Abreu:2021smk,Abreu:2023rco} into six-point kinematics. All such embeddings together contribute another 1,350 letters.

We should also consider additional letters arising from genuinely six-point non-planar cuts of the amplitudes, for which the prescriptive integrand representation of six-point $\mathcal{N}{=}4$ sYM amplitudes in \cite{Bourjaily:2019iqr,Bourjaily:2021iyq} provides useful guidance. The two-loop sYM integrands in four dimensions with non-planar topologies are spanned by the hexa-box and double-pentagon topologies. We therefore perform a Landau analysis of two genuinely six-point cuts, shown as the first two graphs in Fig.~\ref{fig:landau-graphs}. They correspond to $\mathcal{I}_6$ and $\mathcal{I}_{12}$ in Ref.~\cite{Bourjaily:2019iqr}. We adopt the geometric Landau analysis \cite{He:2024fij} and classify the corresponding Schubert configurations to construct letters from these two cuts. It is worth mentioning that the two cuts share a subtopology, shown as the third graph in Fig.~\ref{fig:landau-graphs}, which is denoted by $\mathcal{I}_{21}$ in the prescriptive unitarity paper. In total, these cuts give rise to four additional Landau divisors and 990 new even letters. The Landau divisors associated with the third cut also lead to a class of parity-odd letters and a class of Galois-odd letters constructed from a genuine square root appearing in the one-mass five-point integrals, yielding 180 and 360 new letters.

Together, these contributions bring the candidate alphabet to 4,519 letters, which we summarize in Table~\ref{tab:alphabet}.

\topic{\underline{2. The color-dressed prefactors}}\quad 
We organize the ansatz for both MHV and NMHV hard functions as in \eqref{eq:ansatz}, assuming that four-dimensional cuts span the kinematic prefactors of the hard function symbols. Once the result is uniquely fixed by the bootstrap and independently checked, this provides strong evidence for the validity of the conjecture. The two-loop color factors have rank 120 in the space of 200 trace coefficients~\cite{Edison:2012fn}. For the MHV sector, a complete set of $P_{\alpha}^{(0)}$ is provided by the 38 prescriptive integrands and their permutations in \cite{Bourjaily:2019iqr}. The independent kinematic on-shell functions are the 24 Kleiss--Kuijf orderings of the Parke--Taylor factors. Together, these yield 415 linearly independent combinations. Of these, 60 appear at leading color, while the remaining 355 basis elements can all be chosen from the $2|4$ double-trace coefficients.

For the NMHV sector, we take the four-dimensional supersymmetric residues of the 80 prescriptive cuts in~\cite{Bourjaily:2021iyq}. Simultaneously permuting colors and momenta yields 2,250 independent $P_{\alpha}^{(1)}$, of which 300 appear at leading color. Among these prefactors, there is a class of algebraic leading singularities involving the inverse of the square root, arising from a double-pentagon maximal cut. The corresponding prefactor is given by the difference between the maximal residues evaluated on the two solutions to the maximal-cut equations.

\begin{table}[tb]
\caption{\label{tab:constraints}Number of unknowns after each constraint.}
\centering\small
\begin{tabular*}{\columnwidth}{@{\extracolsep{\fill}}lrr@{}}
\toprule
Cumulative condition & MHV & NMHV\\
\midrule
Integrable ansatz & 154,172,500 & 835,875,000\\
Simultaneous $S_6$ & 221,518 & 1,167,028\\
Cancellation of spurious poles & 221,518 & 90,504\\
Timelike collinear factorization & 1,172 & 4\\
Spacelike color projection & 0 & 0\\
\bottomrule
\end{tabular*}
\end{table}

Finally, we construct the ansatz by imposing symmetry constraints, followed by the cancellation of spurious poles arising from the kinematic prefactors. We allow 25 Mandelstam invariants $s_I$, with $I\subset\{1,\ldots,6\}$, in the first entry and the full alphabet in each subsequent entry to construct integrable weight-four symbols. The 371,500 integrable scalar symbols give $371{,}500\,N_k$ coefficients before imposing symmetry (Table~\ref{tab:constraints}). Furthermore, we impose $S_6$ symmetry under simultaneous permutations of the external states, color factors, and symbol letters. 

While MHV prefactors have only physical collinear poles, NMHV leading singularities can also have spurious poles at kinematic configurations away from physical singularities. For example, $\langle1|(p_2+p_3)|4]$ can vanish while all physical channels remain finite. Such poles must cancel in the full ansatz. We compute the residues of all $P_\alpha^{(1)}$ at these poles and restrict the corresponding symbols to the associated divisors. Requiring the cancellation of the residues of the full ansatz on both sheets of the two permutation orbits of spurious poles leaves 90,504 free coefficients in the NMHV sector.

\begin{figure*}[t]
\centering

\definecolor{splitink}{HTML}{243746}
\definecolor{hardline}{HTML}{4D5B62}
\definecolor{collinear}{HTML}{236366}
\definecolor{framegray}{HTML}{8C9699}
\definecolor{blobfill}{HTML}{F0F4F4}
\tikzset{split flow/.style={postaction={decorate},decoration={markings,
  mark=at position #1 with {\arrow{Stealth[length=5pt,width=4pt]}}}}}
\resizebox{.65\textwidth}{!}{%
\begin{tikzpicture}[
  x=1cm,y=1cm,line cap=round,line join=round,
  every node/.style={text=splitink,inner sep=0pt,outer sep=0pt},
  heading/.style={anchor=west,font=\fontsize{10.7}{12}\selectfont},
  leg label/.style={font=\fontsize{10}{11}\selectfont},
  fraction label/.style={font=\fontsize{8.9}{10}\selectfont},
  hard leg/.style={draw=hardline,line width=.72pt},
  splitting/.style={draw=collinear,line width=1.03pt},
  hard blob/.style={circle,draw=splitink,fill=blobfill,line width=.8pt,
    minimum size=8mm,inner sep=0pt,font=\fontsize{11.4}{13}\selectfont}]
  \path[use as bounding box] (-2pt,-2pt) rectangle
    ([xshift=2pt,yshift=2pt]10.90,3.58);
  \draw[framegray!50,line width=.4pt] (5.25,.14)--(5.25,3.42);
  \node[heading] at (.10,3.31) {\textbf{(a)}\enspace Timelike splitting};
  \coordinate (HT) at (1.54,1.73);
  \coordinate (JT) at (3.12,1.73);
  \foreach \legid/\ypos in {1/2.55,2/2.02,3/1.44,4/.91}{
    \draw[hard leg] (.36,\ypos)--(HT);
    \node[leg label,anchor=east] at (.28,\ypos) {$\legid$};
  }
  \draw[splitting,split flow=.68] (HT)--(JT);
  \draw[splitting,split flow=.64] (JT)--(4.70,2.11);
  \draw[splitting,split flow=.64] (JT)--(4.70,1.35);
  \fill[collinear] (JT) circle[radius=1.45pt];
  \node[hard blob] at (HT) {$H_5$};
  \node[leg label] at (2.41,2.00) {$P$};
  \node[leg label,anchor=west] at (4.79,2.14) {$5$};
  \node[leg label,anchor=west] at (4.79,1.32) {$6$};
  \node[fraction label] at (2.53,.31) {$0<x<1$};
  \node[heading] at (5.50,3.31) {\textbf{(b)}\enspace Spacelike splitting};
  \coordinate (JS) at (6.36,1.72);
  \coordinate (HS) at (8.50,1.72);
  \draw[splitting,split flow=.70] (5.51,1.72)--(JS);
  \draw[splitting,split flow=.69] (JS)--(HS);
  \draw[splitting,split flow=.64] (JS)--(7.61,2.28);
  \fill[collinear] (JS) circle[radius=1.45pt];
  \node[leg label] at (5.75,1.95) {$5_{\mathrm{in}}$};
  \node[leg label,anchor=west] at (7.67,2.34) {$6_{\mathrm{out}}$};
  \node[leg label] at (7.43,1.48) {$P_{\mathrm{in}}$};
  \draw[hard leg,split flow=.53] (7.64,.88)--(HS);
  \node[leg label,anchor=east] at (7.58,.85) {$1_{\mathrm{in}}$};
  \foreach \legid/\xpos/\ypos in {2/10.24/2.51,3/10.49/1.72,4/10.24/.93}{
    \draw[hard leg,split flow=.67] (HS)--(\xpos,\ypos);
    \node[leg label,anchor=west] at (\xpos+.09,\ypos) {$\legid$};
  }
  \node[hard blob] at (HS) {$H_5$};
  \node[fraction label] at (7.76,.31) {$x<0$};
\end{tikzpicture}%
}
\caption{\label{fig:boundaries}Collinear limits $p_5\parallel p_6$, with $x$ the momentum fraction carried by $p_6\to xP$ and $H_5$ denoting the reduced five-point hard function. (a) Timelike splitting ($0<x<1$), where two outgoing gluons $5,6$ split from a massless parent $P$. (b) Spacelike splitting ($x<0$), where incoming legs $1_{\mathrm{in}},5_{\mathrm{in}}$ scatter into outgoing legs $2,3,4$ and $6_{\mathrm{out}}$ via an incoming parent $P_{\mathrm{in}}$.}
\end{figure*}
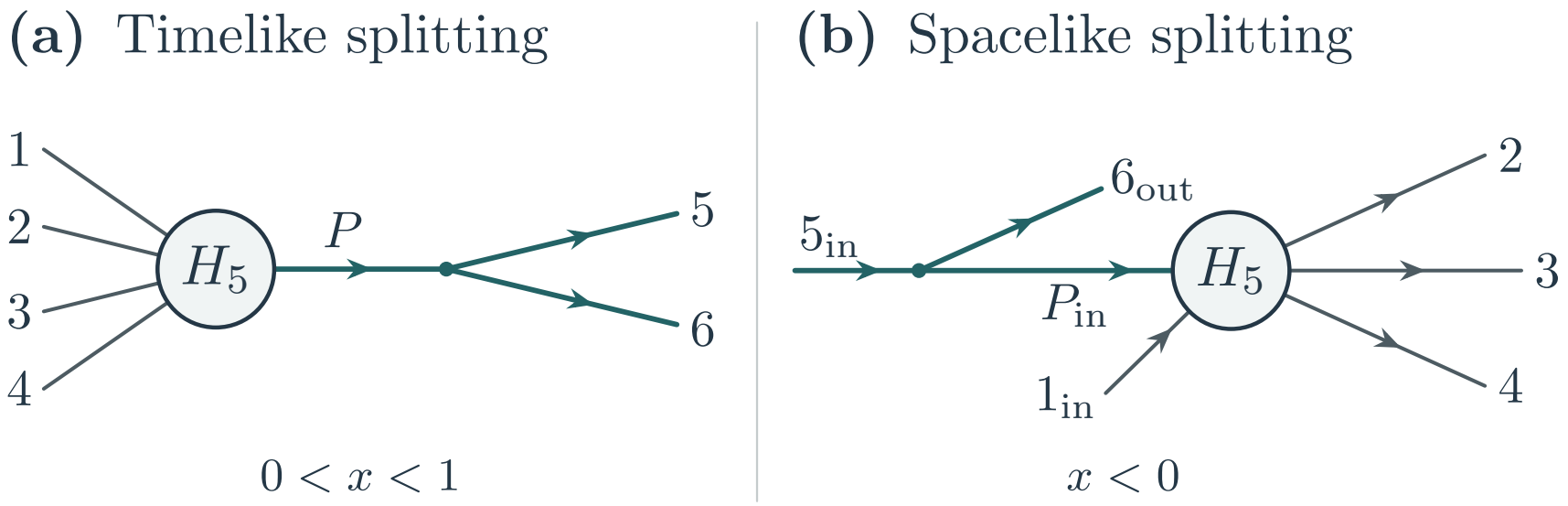

\section{Two physical limits}
To fully fix the ansatz, we only need two physical limits as boundary conditions.

\topic{\underline{1.Timelike collinear limit}} \quad We consider two outgoing gluons with $p_5\to(1-x)P$ and $p_6\to xP$, where $0<x<1$ [Fig.~\ref{fig:boundaries}(a)]. In this limit, the hard function develops a collinear divergence, and its leading behavior obeys the factorization formula~\cite{Kosower:1999xi}
\begin{equation}
 \lp_{56}H_6^{(2,k)}
   =\sum_{k_0=0}^{k}\sum_{\ell=0}^2
   \Sp_H^{(2{-}\ell,k{-}k_0)}(5,6;P)\,
   H_5^{(\ell,k_0)}\,,
 \label{eq:col}
\end{equation}
where $\lp_I$ retains all terms at leading power, including logarithms, in the indicated limit of legs $I$ (here $p_5\parallel p_6$). The hard splitting operators $\Sp_H^{(\ell,k)}(5,6;P)$ are obtained from the $\ell$-loop collinear splitting amplitudes after the infrared subtraction of the full amplitude as in \eqref{eq:Hdef}. We use the two-loop splitting amplitudes~\cite{Anastasiou:2003kj,Bern:2004cz} and the full-color five-point hard functions~\cite{Chicherin:2018yne,Abreu:2018aqd}. In Eq.~\eqref{eq:col}, $k$ and $k_0$ label the six- and five-point helicity sectors, respectively, so the splitting operator carries Grassmann degree $4(k-k_0)$.

We then match the residues of the collinear poles as functions of the momentum fraction, the five-point kinematics, and the collinear logarithm $\log[(-s_{56}-i0)/\mu^2]$. In the MHV sector, only Parke--Taylor factors with adjacent legs $p_5$ and $p_6$ contribute. In the NMHV sector, the two helicity branches provide separate constraints. The $\langle56\rangle\to0$ pole arises from $\Sp_H^{(\ell,0)}(5,6;P)$, which multiplies a five-point NMHV hard function. The $[56]\to0$ pole, on the other hand, arises from the splitting superamplitude $\Sp_H^{(\ell,1)}(5,6;P)$, which increases the MHV degree by one and multiplies a five-point MHV hard function. These constraints leave 1172 free coefficients in the MHV ansatz and four free coefficients in the NMHV ansatz.

\topic{\underline{2. Spacelike collinear limit}}\quad To fix the remaining unknowns, we consider the spacelike $p_5\parallel p_6$ collinear limit~\cite{Catani:2011st,Henn:2024qjq,Buccioni:2026mfg,Becher:2026plj}. We take legs $p_1$ and $p_5$ to be incoming and leg $p_6$ to be outgoing, so that the parent momentum $P$ is incoming and $x=s_{16}/(s_{16}+s_{15})<0$ [Fig.~\ref{fig:boundaries}(b)]. Before taking the collinear limit we encircle $[16]=0$ counterclockwise, with $\delta_{16}=\Disc_{s_{16}}/(2\pi i)$ and $\delta_{16}\log s_{16}=1$~\footnote{This convention reverses the orientation of $\Gamma_1$ in Ref.~\cite{Henn:2024qjq}}. Only $s_{16}$ winds among the physical first entries. We therefore select words beginning with $s_{16}$, remove that entry, and take $p_5\parallel p_6$ in the remaining three entries. We strip off the tree-level kinematic splitting factor on each helicity branch. The subsequent continuation to $x<0$ takes place within the collinear kinematics.

Spacelike factorization restricts the color structures that can multiply each remaining three-entry symbol word, and these restrictions alone turn out to be sufficient to fix both ansatz. In particular, the generalized splitting operator in this spacelike collinear limit contains a color dipole $\T_1\cdot\T_6$ and commutators $[\T_1\cdot\T_6,\T_6\cdot\T_I]$ for each outgoing hard spectator $I=2,3,4$~\cite{Henn:2024qjq}. Contributions from infrared subtraction and one-loop splitting acting on the one-loop five-point amplitude complete the set of allowed color tensors. We project the discontinuity onto color combinations orthogonal to all these tensors. Each such projection must vanish. In MHV, the collinear residues span 144 dimensions across 200 traces and six five-point Parke--Taylor orderings. The allowed tensors span 18 of these dimensions. Ten contractions of the three remaining entries suffice to fix all 1,172 remaining coefficients in the MHV ansatz. In the NMHV sector, four independent color projections fix the last four parameters. This completes the bootstrap calculation in both helicity sectors.

\section{The results}
We now discuss the bootstrapped results.

\topic{\underline{1. The MHV and NMHV alphabets}}\quad
We summarize the final counting of symbol letters in Table~\ref{tab:alphabet}, classifying the 4,519 letters according to their origins. Remarkably, among the four genuine six-point nonplanar Landau divisors shown in Fig.~\ref{fig:landau-graphs}, only $\mathcal{I}_{21}$ gives rise to new letters that survive in the amplitudes. All 720 letters associated with this divisor appear in the resulting symbols, exclusively in the third entry. Moreover, in the MHV symbol, all algebraic letters involving genuine square roots are confined to the second and third entries.

Entry by entry, the NMHV alphabet contains all letters appearing in the corresponding entry of the MHV symbol. In total, the NMHV symbol involves 1,020 additional letters. The numbers of distinct letters appearing in the four entries are $(25,544,1264,894)$ for MHV and
$(25,574,1564,1729)$ for NMHV~
\footnote{In our basis, the MHV and NMHV symbols involve $1{,}984$ and $3{,}004$ letters, respectively. Allowing multiplicative changes of basis, the minimal alphabet sizes are $1{,}624$ and $3{,}004$, with respective entry-wise ranks $(25,364,1264,534)$ and $(25,394,1564,1729)$.}. The most substantial enlargement occurs in the final entry, which in the NMHV symbol contains all ten three-particle invariants, as well as 105 letters that invert under a sign flip of a K\"all\'en square root.

\topic{\underline{2. Independent checks}}\quad
At leading color we reproduce the known planar MHV and NMHV symbols~\cite{Goncharov:2010jf,Dixon:2011nj}. The spacelike splitting formula predicts both the color structure and the kinematic dependence of spectator correlations, whereas only the former was used in our bootstrap. We verify that, in the MHV sector, the complete weight-three discontinuity agrees word by word with the generalized splitting formula~\cite{Henn:2024qjq} for all 200 trace coefficients and all six five-point Parke--Taylor orderings.

In the timelike triple-collinear limit, we reproduce the full-color two-loop MHV $1\to3$ splitting symbol by factorizing our results onto the four-point hard functions~\cite{He:2026hzr,Cai:2026bhi}. For NMHV, the four-point amplitude is again MHV, and hence the additional Grassmann degree must be carried entirely by the splitting amplitude. Direct extraction from our six-point symbol reproduces all 31 color and helicity coefficients obtained from four-point half-BPS form factors~\cite{Liu:2026ayy} word by word.

In the soft limit, the MHV symbol reproduces the two-loop positive-helicity soft current, including its three-parton color correlation, for all 200 trace coefficients~\cite{Dixon:2019lnw}.

In the multi-Regge limit of $2\to4$ scattering, the one-loop gluon Regge trajectory fixes the coefficient of the squared energy logarithm at two loops, including its dependence on the three momentum transfers and its proportionality to the Born color tensor~\cite{Fadin:2006bj}. The MHV result reproduces the full transverse dependence in all 200 traces for three rapidity hierarchies. For the NMHV components with negative-helicity legs $\{1,2,4\}$ and $\{1,2,5\}$, we verify all $6\times6$ transverse projections of the quadratic logarithm at three configurations. The cubic and quartic logarithms vanish at each configuration. In 104 subleading traces the two contributions to the quartic logarithm cancel trace by trace. On the planar Mandelstam sheet we also reproduce the known MHV discontinuity~\cite{Lipatov:2010qg} and the leading logarithm of the NMHV helicity-flip discontinuity~\cite{Lipatov:2012gk}.

Finally, the results satisfy the Steinmann relations. In both helicity sectors, all 90 ordered pairs of distinct three-particle channels give zero in the first two entries, with the remaining entries unrestricted. The extended Steinmann relations familiar from planar amplitudes~\cite{Caron-Huot:2016owq,Caron-Huot:2019bsq,He:2021mme} fail in both sectors. For the continuation paths used here, entries two and three give nonzero contractions for 52 ordered pairs. For example, in the MHV sector, $(s_{123},s_{124})$ leaves $s_{23}\otimes s_{24}$ with coefficient $+1$ in the double trace $\tr[12]\tr[3456]/N_c$ for $\PT(132456)$. Rational and algebraic terms each supply half the coefficient.

\topic{\underline{3. Spacelike triple-collinear splitting corrections}}\quad
As additional results, we extract the weight-three symbols of the two-loop spacelike triple-collinear splitting corrections associated with the $s_{15}$ discontinuity. In the all-outgoing convention, legs $1,4$ are incoming, while legs $2,3,5,6$ are outgoing. We take
\begin{equation}
 p_i\to z_iP\,\,(i=4,5,6),\,\, z_4+z_5+z_6=1,\, z_5,z_6<0,
\end{equation}
with $s_{456}\to0^-$ and $P^2=0$. The reduced hard process therefore has incoming legs $1,P$ and outgoing legs $2,3$. We retain the full color dependence and a general transverse azimuthal angle $\phi$ in this limit.

For the positive winding $s_{15}\to s_{15}e^{2\pi i}$ at fixed reduced hard kinematics, with $\delta_{15}=\Disc_{s_{15}}/(2\pi i)$, we first determine the contracted combination
\begin{equation}
 K_{h_4h_5h_6}^{(2,k)}H_4^{(0)}
:=
\lp_{456}\delta_{15}H_{6}^{(2,k)}
{-}K_{h_4h_5h_6}^{(1,k)}H_4^{(1)} .
\end{equation}
Here $h_i$ is the helicity of gluon $i$, and $H_6^{(L,k)}$ denotes the corresponding gluon component. $H_4^{(L)}$ denotes the $L$-loop four-gluon hard function of the reduced process $(1,P\to 2,3)$, and the one-loop splitting operator $K_{h_4h_5h_6}^{(1,k)}$ is defined analogously by $K_{h_4h_5h_6}^{(1,k)}H_4^{(0)}:=\lp_{456}\delta_{15}H_6^{(1,k)}$.  In our one-loop color space, any map annihilating $H_4^{(0)}$ also annihilates $H_4^{(1)}$, so the subtraction is unambiguous. By extracting components of our result, we consider four gluon-helicity configurations
$(+++),(-++),(+-+),(++-)\to P^+$.
The first configuration has $k=0$ and the other three have $k=1$.

Once these contracted combinations are obtained, we reconstruct the splitting operator by matching them to a span of color-operator representatives,
\begin{equation}
 \mathcal S\!\left[K_{h_4h_5h_6}^{(2,k)}\right]
 =\frac{1}{N_c^2}\sum_{a=1}^{8}\mathcal O_a\,\mathcal F_{a,h_4h_5h_6},
\end{equation}
where the overall $1/N_c^2$ reflects the two-loop normalization of Eq.~\eqref{eq:colour-decomposition}, and each weight-three symbol $\mathcal F_{a,h_4h_5h_6}$ includes the rational helicity prefactors and the leading collinear pole. We define
$\mathbf T_{ij}=\mathbf T_i\!\cdot\!\mathbf T_j$ and the insertion maps 

\begin{equation}
(E_1)^{a_4a_5a_6}_{a_P}:=-2f^{a_4a_5b}f^{ba_6a_P},
(E_2)^{a_4a_5a_6}_{a_P}=(E_1)^{a_4a_6a_5}_{a_P}.
\end{equation}
We find that the following eight color maps suffice for all four helicity configurations:
\begin{align}
	\mathcal O_1 &= N_c\mathbf T_{15}E_1,
	&\mathcal O_5 &=
	\mathbf T_{15}(\mathbf T_{14}+\mathbf T_{24}+\mathbf T_{34})E_1,
	\nonumber\\
	\mathcal O_2 &= [\mathbf T_{12},\mathbf T_{15}]E_1,
	&\mathcal O_6 &= N_c\mathbf T_{15}E_2,
	\nonumber\\
	\mathcal O_3 &= [\mathbf T_{13},\mathbf T_{15}]E_1,
	&\mathcal O_7 &= [\mathbf T_{12},\mathbf T_{15}]E_2,
	\nonumber\\
	\mathcal O_4 &= [\mathbf T_{14},\mathbf T_{15}]E_1,
	&\mathcal O_8 &= [\mathbf T_{13},\mathbf T_{15}]E_2.
\end{align}
Products act from right to left, and the insertion maps act on the parent generator in each hard trace \footnote{By color conservation and $\mathbf{T}_{45}E_1=-\frac{N_c}{2}E_1$, note that $\mathcal{O}_5=-\mathbf{T}_{15}(\frac{N_c}{2}+\mathbf{T}_{46})E_1$, which reveals that only the four commutator maps $\mathcal O_a$ with $a=2,3,7,8$ genuinely couple to the outgoing hard spectators $I=2,3$, in direct analogy with two-particle spacelike splitting.}. Within the span of these eight color maps and the specified prefactor basis, the reconstructed operator is the unique one to reproduce its complete action on the four-point tree-level hard function.

\topic{\underline{4. Double-soft currents}}\quad 
Furthermore, we also extract two-loop double-soft gluon currents from the six-point amplitudes. We adopt the convention with legs $1,4$ incoming and $2,3,5,6$ outgoing. We take
$p_5=\lambda q_5$ and $p_6=\lambda q_6$ and
$\lambda\to0$, keeping the soft-energy ratio and both soft directions generic. The MHV and NMHV amplitudes yield the $++$ and $+-$ soft-helicity components, respectively, with hard helicities $1^-2^-3^+4^+$.

We then subtract the lower-loop products at symbol level,
\begin{equation}
\begin{aligned}
J_{H,\sigma}^{(2)}H_4^{(0)}
={}&\lp_{56}^{\rm soft}H_{6,\sigma}^{(2)}
   -J_{H,\sigma}^{(1)}H_4^{(1)}-J_{\sigma}^{(0)}H_4^{(2)}.
\end{aligned}
\end{equation}
Here $\sigma=h_5h_6\in\{++,+-\}$ labels the soft helicities. $J_{H,\sigma}^{(L)}$ is the infrared-subtracted $L$-loop double-soft current, with $J_{H,\sigma}^{(0)}=J_\sigma^{(0)}$. The projection $\lp_{56}^{\rm soft}$ selects the $\lambda^{-2}$ terms in the simultaneous double-soft limit. After collecting prefactor relations, the two results involve 208 and 376 distinct letters, respectively, with full color and generic angular dependence retained.

We also construct the unique operator representatives in a common basis of 120 color maps, generated by dressing tree-level double-emission color structures with up to two dipoles
$\mathbf T_i\!\cdot\!\mathbf T_j$ and the corresponding powers of $N_c$, up to the ambiguity of color maps $\Delta _{H,\sigma}^{(2)}$ satisfying $\Delta _{H,\sigma}^{(2)}H_4^{(0)}=0$. These representatives reproduce the extracted actions exactly.

\section{Conclusion}
We have bootstrapped the full-color two-loop six-gluon hard functions in $\mathcal N=4$ sYM theory in both the MHV and NMHV sectors at the symbol level, using a symbol alphabet from Landau--Schubert analysis and color-dressed prefactors from four-dimensional cuts. Both planar symbols follow from the bootstrap.  Our results have been independently checked, and their various limits also provide full-color symbol data for spacelike triple-collinear splitting corrections and double-soft gluon currents.

Our results also open up several interesting directions for future research. An important next step is to uplift the symbol-level results to the function level. Moreover, the behavior of our results in (next-to-)multi-Regge and double spacelike collinear kinematics deserves further investigation \cite{Caron-Huot:2020vlo,Byrne:2022wzk,Duhr:2025lyg}. Finally, as a parallel development, the two-loop six-point amplitudes in $\mathcal{N}{=}8$ supergravity will be presented in a separate paper \cite{toappear}.

\textbf{Acknowledgement.} Q.C. is supported by the Westlake Fellows Program at Westlake University. Q.Y.
is supported by the European Union (ERC, UNIVERSE PLUS, 101118787). Views and opinions expressed are however those of the authors only and do not necessarily reflect those of the European Union or the European Research Council Executive Agency. Neither the European Union nor the granting authority can be held responsible for them. AI systems assisted with calculations, checks, and manuscript preparation. The authors take full responsibility for the scientific content.

\textbf{Data availability.}
The accompanying Mathematica package is available
on Zenodo~\cite{Cao:SixGluonAncillary}.
It contains the complete MHV and NMHV symbols, the
alphabet, the color and kinematic prefactors, the
spacelike triple-collinear splitting corrections and
the double-soft gluon currents.

\bibliographystyle{apsrev4-2}
\bibliography{references}
\clearpage
\twocolumngrid
\appendix
\setcounter{secnumdepth}{2}
\fontsize{9.5}{11.2}\selectfont
\end{document}